\documentclass[aps,prl,twocolumn,superscriptaddress,nofootinbib,floatfix]{revtex4-2}
\usepackage{amsmath,amssymb,graphicx}
\usepackage[colorlinks=true,citecolor=blue,linkcolor=blue,urlcolor=blue]{hyperref}
\newcommand{\lz}{\ell_0}
\newcommand{\dd}{\mathrm d}
\usepackage{orcidlink}
\begin{document}
\setcounter{secnumdepth}{1}

\title{Charge without charge in T-duality-inspired Wheeler wormholes}

\author{Kimet Jusufi\,\orcidlink{0000-0003-0527-4177}}
\affiliation{Physics Department, University of Tetova, 1200 Tetova, North Macedonia}

\date{\today}

\begin{abstract}
We construct exact, smooth, reflection-symmetric charged wormholes and black bounces in
four-dimensional Einstein gravity with a phantom dilaton and a nonminimal Maxwell coupling.
The minimum areal radius is the zero-point length $\lz$, and the coupling
$Z=(1+\lz^2/\Sigma^2)^{3/2}$ reproduces the T-duality-inspired electric field as a function of
the areal radius $\Sigma$. The two  asymptotically flat ends carry opposite
displacement charges $\pm Q$ without charged matter. Reflection symmetry and asymptotic
flatness fix the ADM mass at each end to $M\simeq0.637\,Q^2/\lz$, with no independent mass
parameter. At fixed $\lz$, the reconstructed scalar potential scales as $Q^2$.
Across the reconstructed family, $|Q|<Q_*\simeq1.287\lz$ gives a classically traversable wormhole,
$|Q|=Q_*$ gives an extremal null throat with $\mathrm{AdS}_2$ and $S^2$ radii
$2.41\lz$ and $\lz$, respectively, and $|Q|>Q_*$ gives a black bounce.  Test-scalar transmission is power-law suppressed at low frequency and becomes appreciable for
frequencies of order $\lz^{-1}$ in the benchmark geometry. Signal propagation with quantum
backreaction at a Planck-size throat remains an open question. We propose that an external
electric field could nucleate an extremal Wheeler wormhole via the Schwinger mechanism,
supported by the infinite Euclidean throat and a weak-field worldline estimate. An ER\,=\,EPR interpretation requires a gravitational saddle whose
continuation prepares an entangled pair with a nontraversable bridge between its exteriors.
\end{abstract}

\maketitle

\section{Introduction}
In 1935 Einstein and Rosen proposed that elementary particles might be
described by bridges joining two sheets of spacetime, so that no singular point source would be
needed~\cite{ER}. Two decades later Wheeler turned the idea into the program of
geometrodynamics~\cite{Wheeler,MisnerWheeler}. A noncontractible two-sphere can carry a conserved electric displacement flux. Electric field lines enter one mouth of a wormhole and emerge from the other, so that
from outside each mouth looks like a point charge, $+Q$ or $-Q$, although no charged matter is
present anywhere. The mass of the configuration would likewise be the energy of the trapped field:
\emph{charge without charge} and \emph{mass without mass}. Misner and Wheeler presented this as a
purely classical, geometric account of charge and mass~\cite{MisnerWheeler}. Wheeler later placed such
handles in the quantum foam of spacetime at the Planck scale.

The program met three classical obstacles.
\begin{enumerate}
\item A static throat cannot be held open by ordinary matter: the flare-out condition requires a
violation of the null energy condition~\cite{MorrisThorne,Visser}. Einstein--Maxwell theory alone
gives only the Einstein--Rosen bridge of the Reissner--Nordstr\"om spacetime, which pinches off
before any signal can cross it.
\item A point-like mouth carries a divergent field and self-energy.
\item Classical topology-change obstructions depend on the causal and energy hypotheses of the relevant theorems~\cite{Geroch,Tipler}.
\end{enumerate}

Each obstacle now has a known remedy in some setting. Traversable throats can be supported by
phantom scalars, as in the Ellis--Bronnikov wormhole~\cite{Ellis,Bronnikov73}, or by quantum,
Casimir-like negative energy in Einstein--Maxwell theory with charged fermions~\cite{MMP}. Simpson and
Visser introduced \emph{black bounces}, in which the areal radius $\Sigma=\sqrt{x^2+a^2}$ never drops
below a minimal value, interpolating between regular black holes and traversable
wormholes~\cite{SV}. Charged and more general black bounces followed~\cite{Franzin,Lobo2021}, and
their field sources were identified in phantom scalars, Maxwell fields and nonlinear
electrodynamics~\cite{BF,HuangYang,BW}. Huang and Yang in particular obtained exact electrically
charged Ellis wormholes and black bounces in phantom Einstein--Maxwell--scalar
theory~\cite{HuangYang}. Gravitational instantons describe pair production for certain
Reissner--Nordstr\"om geometries~\cite{GarfinkleStrominger,GGS}. The ER\,=\,EPR proposal relates
entanglement and bridges in specific settings~\cite{MaldacenaSusskind,JensenKarch,Sonner}.
 Jusufi et al.~\cite{JusufiNonlocalEREPR} explored this connection using
wormhole geometries supported by T-duality-inspired nonlocal gravitational self-energy
and identified a nontraversable limiting geometry compatible with ER\,=\,EPR.
A related semiclassical construction regularized the Aichelburg--Sexl geometry
for a photon pair and found a zero-throat Einstein--Rosen interpretation of
its transverse geometry~\cite{JusufiPhotonPairEREPR}.

The divergence at a point source is cured by the zero-point length $\lz$ of spacetime. Padmanabhan
showed that requiring path-integral amplitudes to be invariant under $\ell\to\lz^2/\ell$ is
equivalent to adding $\lz^2$ to spacetime intervals~\cite{Padmanabhan}, and string T-duality gives
the same structure with $\lz\propto\sqrt{\alpha'}$~\cite{SSP,FSP}. The same string framework
also contains the dilaton: it belongs to the massless closed-string spectrum, its value sets the
gauge coupling, and it transforms under T-duality~\cite{GibbonsMaeda,GHS,Buscher,GPR}. A zero-point
length and a dilaton therefore have a common stringy origin, and this is the motivation for letting
a dilaton carry $\lz$ into a covariant action. The resulting static potentials are
finite, $\propto(r^2+\lz^2)^{-1/2}$. For electrodynamics the field
$E=Qr/(r^2+\lz^2)^{3/2}$ vanishes at the source~\cite{GaeteNicolini}. These profiles have produced
regular neutral and charged black holes~\cite{NSW,GJN} and T-duality-inspired black bounces~\cite{Alencar}.

Most of these geometries, however, rest on effective sources inserted into Einstein's equations
rather than on an action. For charged configurations the T-duality field then exchanges energy with an
effective current, and the Maxwell stress tensor alone is not conserved~\cite{GJN}. A covariant
formulation is needed.  Here a local, dilaton-dependent gauge coupling reproduces the static electric profile associated
with the nonlocal T-dual form factor. Using $|x|$ in the flat-space electric profile
preserves reflection symmetry but gives the field a cusp at $x=0$. In a static region the
proper radial distance from the throat is $\left|\int_0^x\dd s/\sqrt{A(s)}\right|$
when the throat lies on that static slice. We use the areal radius throughout.

We impose reflection symmetry and the T-duality-inspired electric profile in the areal radius.
This yields exact solutions of local covariant actions reconstructed charge by charge. At both ends,
the conserved flux gives charges $\pm Q$ and the same ADM mass $M\simeq0.637\,Q^2/\lz$, with
no charged matter. The ratio $|Q|/\lz$ classifies the causal structure across the reconstructed
family. We also give a conditional point-particle estimate for pair creation in an external field.
We use $G=c=1$ and signature $-+++$.

\section{Charged Wheeler wormholes and black bounces}\label{sec:charged}
We seek a local, covariant action whose static solutions meet three requirements at once:
\begin{enumerate}
\item a throat whose areal radius is bounded below by $\lz$;
\item an electric field that follows the T-duality law and carries a conserved charge $Q$;
\item no charged matter anywhere.
\end{enumerate}
Each term in the action below is chosen to meet one of these requirements.
We keep Einstein gravity unmodified, so that every departure from general relativity
is carried by the matter fields and the entropy of any horizon is given by the area law.

A static throat requires $\rho+p_r<0$ at its location~\cite{MorrisThorne,Visser}.
A Maxwell field cannot provide this: for a radial electric field its stress tensor obeys the null
energy condition. We therefore include a scalar $\phi$ with the phantom sign of the kinetic term. It
is the simplest field that violates the null energy condition, and it is the field that supports the
Ellis--Bronnikov wormhole~\cite{Ellis,Bronnikov73}. We call it a dilaton because, as in
string-inspired Einstein--Maxwell--dilaton theories, it multiplies the Maxwell term.

In flat space the T-duality field~\cite{GaeteNicolini} can be written as
\begin{equation}
E=\frac{D}{Z(r)},\qquad D=\frac{Q}{r^2},\qquad Z(r)=\Big(1+\frac{\lz^2}{r^2}\Big)^{3/2},
\label{medium}
\end{equation}
where $D$ is the ordinary Coulomb displacement. In the static sector, T-duality therefore acts like
a medium whose permittivity $Z$ depends on position. A covariant theory cannot depend on $r$
explicitly, but it can depend on a scalar field whose profile encodes position. The coupling
$Z(\phi)F^2$ does exactly this: Gauss's law becomes $\nabla_\mu(ZF^{\mu\nu})=0$, the displacement keeps
its Coulomb form, and $E=D/Z$ inherits the T-dual form factor once $Z$ is a suitable function of
$\phi$. For $Q>0$, imposing this law at fixed $\lz$ gives
$E=D(1+\lz^2D/Q)^{-3/2}$. The explicit $Q$ dependence rules out a single charge-independent
constitutive relation $E(D)$ for this purely electric family within one-invariant nonlinear
electrodynamics. The chosen dilaton coupling $Z(\phi)$ is common to the reconstructed family.

This choice has a string-theory motivation. The zero-point length is inherited from string
T-duality, and it is natural to ask which field of the same theory can carry it into a
four-dimensional action. In the low-energy effective action of string theory, written in the
Einstein frame, the Maxwell field couples as $e^{-2\phi}F^2$~\cite{GibbonsMaeda,GHS}. The string
coupling $g_s=e^{\phi}$, and with it the gauge coupling, is therefore not a constant but the value
of a dynamical field. A position-dependent permittivity, which is exactly what
Eq.~\eqref{medium} requires, is thus the generic situation in string theory and not an ad hoc
device. The dilaton is also tied to T-duality itself. For a circle of radius $R$, the Buscher
rules~\cite{Buscher,GPR} send $R\to\alpha'/R$ and shift the higher-dimensional dilaton,
$\Phi\to\Phi-\ln(R/\sqrt{\alpha'})$, so that the lower-dimensional coupling
$e^{-2\Phi}R$ is invariant. The radius modulus $\ln(R/\sqrt{\alpha'})$ changes sign, and the
self-dual radius is its zero. The zero-point length, in turn, is a four-dimensional remnant of the
same compact dimensions~\cite{SSP,FSP}. The dilaton--modulus sector and $\lz$ thus enter
the four-dimensional theory together.

The solutions below display a suggestive echo of this structure. The scalar vanishes at the throat
and changes sign under the reflection $x\to-x$, while the coupling $Z(\phi)$ is even. If $\phi$ is
read as a modulus of this kind, the two asymptotic ends are exchanged by a $\mathbb Z_2$ of the
T-duality type, with the throat at its fixed point. We offer this as an analogy, not a derivation.
The tree-level string action has an exponential coupling and a positive kinetic term, whereas we
need a specific $Z(\phi)$ and the phantom sign. Phantom (``anti-'') dilatons have nonetheless been
studied in string-inspired Einstein--Maxwell--dilaton gravity~\cite{GibbonsRasheed,CFR}. The theory
is string inspired in the same sense in which the zero-point length is T-duality inspired: the
ingredients come from string theory, while their precise form is fixed by the four-dimensional
problem.

Finally, a self-interaction $V(\phi)$ is needed for Einstein's equations to
close. It is not chosen freely but determined by them, as in other reconstructions of
throat geometries~\cite{BF,BW}. Altogether, we consider
\begin{equation}
S=\frac{1}{16\pi}\int\dd^4x\sqrt{-g}\Big[R+2(\partial\phi)^2-2V(\phi)-Z(\phi)F_{\mu\nu}F^{\mu\nu}\Big],
\label{action}
\end{equation}
where the kinetic sign of $\phi$ is phantom. Variation with respect to the metric, the gauge field and the dilaton gives
\begin{align}
G^\mu{}_\nu={}&-2\big(\partial^\mu\phi\,\partial_\nu\phi-\tfrac12\delta^\mu_\nu(\partial\phi)^2\big)
-\delta^\mu_\nu V\nonumber\\
&+2Z\big(F^{\mu\alpha}F_{\nu\alpha}-\tfrac14\delta^\mu_\nu F^2\big),\label{einstein}\\
0={}&\nabla_\mu(ZF^{\mu\nu}),\\
0={}&4\Box\phi+2V_{,\phi}+Z_{,\phi}F^2 .\label{gauge}
\end{align}
By the contracted Bianchi identity, the dilaton equation follows from the other two wherever
$\phi'\neq0$. The total stress-energy tensor is therefore conserved: the energy that the T-duality inspired field
would exchange with an effective current in flat space is carried by the dilaton.

We consider the static ansatz
\begin{equation}
\dd s^2=-A(x)\dd t^2+\frac{\dd x^2}{A(x)}+\Sigma^2\dd\Omega^2,\qquad \Sigma^2=x^2+\lz^2 .
\label{ansatz}
\end{equation}
The areal radius $\Sigma$ is smallest at $x=0$, so the throat sits at $x=0$ and has radius
$\Sigma_{\rm th}=\min_x\Sigma=\lz$ and area $4\pi\lz^2$. The throat radius is the zero-point length.
With a radial electric field, the system separates into three steps.
\begin{enumerate}
\item The combination $G^t{}_t-G^x{}_x$ gives $\phi'^2=\Sigma''/\Sigma$, so
$\phi=\arctan(x/\lz)$ and $x=\lz\tan\phi$, $\Sigma=\lz\sec\phi$. The dilaton is thus a good radial
variable on $-\pi/2<\phi<\pi/2$. Throughout, trigonometric functions of $\phi$ refer to the dilaton,
not to an angle on the sphere. Since $\cos\phi=\lz/\Sigma>0$ vanishes only at spatial infinity, factors of
$\sec\phi$ below signal asymptotic growth, not singularities.
\item Gauss's law reads $Z\Sigma^2E=Q$.
\item The combination $G^t{}_t-G^\theta{}_\theta$, which contains only the gauge stress, gives
\begin{equation}
A''-\frac{2(A-1)}{\Sigma^2}=\frac{4Q^2}{Z\Sigma^4}.
\label{ode}
\end{equation}
\end{enumerate}
The $xx$ equation then fixes the potential on the solution,
\begin{equation}
V=\frac{1-A-xA'}{\Sigma^2}-\frac{Q^2}{Z\Sigma^4}.
\label{Vrec}
\end{equation}
The dilaton equation follows identically from the remaining equations since
$\phi'=\lz/\Sigma^2$ is nonzero at every finite $x$. The asymptotic scalar profile obeys
$\phi\simeq\pm\pi/2-\lz/x$, so the magnitudes of the scalar falloff coefficients at the two
ends are both $\lz$.

The homogeneous solutions of Eq.~\eqref{ode} are $\Sigma^2$, which is even, and
$x/2\lz^2+\Sigma^2\arctan(x/\lz)/2\lz^3$, which is odd. The odd solution carries the free mass
parameter of the Bronnikov--Fabris black universes~\cite{BF}. Take $Z(\phi)$ even and demand
$A(-x)=A(x)$. Parity then removes the odd solution, and asymptotic flatness removes $\Sigma^2$.
Integrating Eq.~\eqref{ode} in the dilaton variable gives the unique solution, which takes a
compact form after two substitutions. Define
\begin{equation}
F(\phi)=\int_0^{\phi}\frac{\dd\psi}{Z(\psi)},
\label{FG}
\end{equation}
and 
\begin{equation}
G(\phi)=\int_{\phi}^{\pi/2}\cos^2\!\psi\,F(\psi)\,\dd\psi.
\label{FG}
\end{equation}
Then
\begin{equation}
A=1-\frac{4Q^2}{\lz^2}\,\frac{\mathcal G(\phi)}{\cos^2\phi}
=1-\frac{4Q^2\,\Sigma^2}{\lz^4}\,\mathcal G(\phi).
\label{general}
\end{equation}
Since $F$ is odd and $\cos^2\psi$ is even, $\mathcal G$ is even and $A(-x)=A(x)$.
Equivalently, with $B=(A-1)/\Sigma^2=-4Q^2\mathcal G/\lz^4$, Eq.~\eqref{ode} reads
$(\Sigma^4 B')'=4Q^2/(Z\Sigma^2)$ with $B'(0)=0$ and $B(+\infty)=0$.
It follows that $A-1=(Q^2/\lz^2)a(\phi)$ and, from Eq.~\eqref{Vrec}, that the reconstructed
action has $V(\phi)=(Q^2/\lz^4)v(\phi)$, with dimensionless functions $a$ and $v$. At fixed $\lz$,
a fixed potential in this family fixes $|Q|$ within the ansatz. The signed displacement flux is the
Maxwell integration constant, and the sign of $Q$ can be reversed at fixed action.

Near $\phi=\pi/2$, $\mathcal G\simeq F(\tfrac\pi2)(\tfrac\pi2-\phi)^3/3$ and
$\tfrac\pi2-\phi\simeq\lz/|x|$, which gives a Schwarzschild falloff. Expanding near
$\phi\to\pm\pi/2$ shows that both ends are asymptotically flat with the \emph{same} mass,
\begin{equation}
M=\frac{2Q^2}{3\lz}\int_0^{\pi/2}\frac{\dd\phi}{Z(\phi)}=\frac{2Q^2}{3\lz}F(\tfrac\pi2) .
\label{massrule}
\end{equation}
The sourceless displacement flux and the boundary conditions fix the ADM mass.
On the traversable branch, the Komar integral at one end, with the Killing time
normalized at infinity, takes the form
\begin{equation}
M=\int_0^\infty\Sigma^2\left(\frac{Q^2}{Z\Sigma^4}-V\right)\dd x .
\label{komar}
\end{equation}
This follows from $R^t{}_t=V-Q^2/(Z\Sigma^4)$ and $A'(0)=0$.
The electromagnetic term contributes $3M/2$ by Eq.~\eqref{massrule}, and
the scalar potential contributes $-M/2$. The phantom kinetic term cancels from
this mass integral and supplies the radial null energy condition violation.
In this sense Wheeler's \textit{mass without mass} is realized through a flux-fixed mass
with no independent mass parameter. At $Q=0$ the reconstruction has $V=0$ and
$A=1$, giving the massless Ellis--Bronnikov wormhole~\cite{Ellis,Bronnikov73}.

We now choose the coupling motivated above. Evaluating the
permittivity~\eqref{medium} at the areal radius $\Sigma$ of the bounce gives
\begin{equation}
Z=\Big(1+\frac{\lz^2}{\Sigma^2}\Big)^{3/2}=(1+\cos^2\phi)^{3/2},
\label{Tdual}
\end{equation}
and 
\begin{equation}
E=\frac{Q\,\Sigma}{(\Sigma^2+\lz^2)^{3/2}} .
\label{Tdual}
\end{equation}
The electric field obeys exactly the T-dual Coulomb law in the areal radius. The coupling is smooth,
even and bounded, $1\le Z\le2\sqrt2$, so the photon has the standard sign everywhere.

\begin{figure*}[t]
\centering
\includegraphics[width=\textwidth]{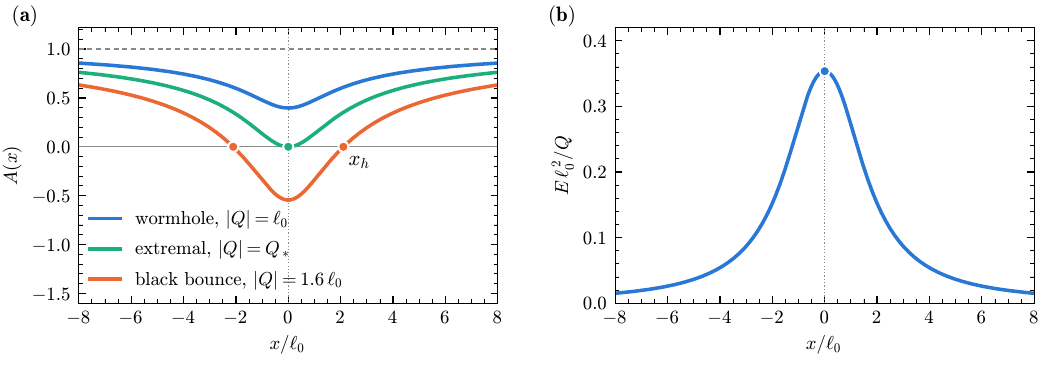}
\caption{(a) Metric function for a classically traversable wormhole ($|Q|=\lz$), the extremal null throat
($|Q|=Q_*$) and a two-sided black bounce ($|Q|=1.6\lz$). Dots mark horizons. For the black bounce the horizons sit at $\pm x_h$ with $x_h\simeq2.10\,\lz$. The dashed line is the asymptotic value $A=1$. The throat is at $x=0$, where $\Sigma=\lz$. (b) The electric
field is even and smooth, obeys the T-dual Coulomb law in the areal radius, and is largest at the
throat.}
\label{fig}
\end{figure*}

Replacing $r$ by $\Sigma$ is a prescription for carrying the flat-space law into curved space, and we
state it as such. In flat space, $r$ is the areal radius of the sphere around the charge, and the
T-dual field is the Coulomb flux density times a form factor. In a curved,
spherically symmetric geometry, Gauss's law is built on the sphere area $4\pi\Sigma^2$. Here the
displacement $D=ZE=Q/\Sigma^2$ obeys the ordinary Gauss law, and $1/Z$ is the T-dual form factor
evaluated at the areal radius. The alternative $r\mapsto|x|$ yields a field
that vanishes at the throat and has a cusp there. For nonzero $Q$, maintaining
$Z\Sigma^2 E=Q$ with that profile would require a divergent coupling at the throat.
The two field profiles agree at leading order at large $|x|$, with relative
corrections of order $\lz^2/x^2$. The magnitude $|E|$ reaches its maximum at the throat, where
$E(0)=Q/(2\sqrt2\,\lz^2)$ [Fig.~\ref{fig}(b)]. A nonzero sourceless flux requires
a nonzero field there because both $Z$ and the throat area are finite and positive.

With Eq.~\eqref{Tdual}, the function $F$ in Eq.~\eqref{FG} becomes one
elliptic function,
\begin{equation}
F(\phi)=J(\phi)=\frac{\mathbf E(\phi\,|\,\tfrac12)}{\sqrt2}
-\frac{\sin\phi\cos\phi}{2\sqrt{1+\cos^2\phi}},
\label{Jdef}
\end{equation}
where $\mathbf E(\phi|m)$ is the incomplete elliptic integral of the second kind. The metric
function is Eq.~\eqref{general} with
\begin{equation}
\mathcal G=\frac12\Big[\int_\phi^{\pi/2}\!\!J\,\dd\psi-\sin\phi\cos\phi\,J(\phi)
-1+\frac{1}{\sqrt{1+\cos^2\phi}}\Big],
\label{Gexplicit}
\end{equation}
obtained by an integration by parts. It is even and smooth, it satisfies Eq.~\eqref{ode}, and the
reconstructed potential and Maxwell field then satisfy Eqs.~\eqref{einstein} and \eqref{gauge}.
At the throat,
\begin{equation}
A(0)=1-2I_0\frac{Q^2}{\lz^2},
\label{I0}
\end{equation}
and 
\begin{equation}
I_0=2\mathcal G(0)=\int_0^{\pi/2}\!J\,\dd\phi-1+\frac{1}{\sqrt2}\simeq0.3017,
\label{I0}
\end{equation}
and the potential takes the value $V(0)=(Q^2/\lz^4)\,v(0)$ with
$v(0)=2I_0-1/(2\sqrt2)\simeq0.24985$. Since $F(\tfrac\pi2)=\mathbf E(\tfrac12)/\sqrt2$, the mass
rule~\eqref{massrule} takes a closed form, and at both ends the lapse has the
Reissner--Nordstr\"om expansion through order $|x|^{-2}$,
\begin{gather}
A=1-\frac{2M}{|x|}+\frac{Q^2}{x^2}+O(|x|^{-3}),\label{RN}\\
\end{gather}
and 
\begin{gather}
M=\kappa\frac{Q^2}{\lz},\qquad \kappa=\frac{\sqrt2\,\mathbf E(\tfrac12)}{3}\simeq0.637 .\label{solution}
\end{gather}
In the areal coordinate $R=\Sigma$, the radial component is
$g_{RR}=A^{-1}(1-\lz^2/R^2)^{-1}$. Its $R^{-2}$ coefficient includes the additional term $\lz^2$.

The gauge potential, normalized to vanish at $x\to+\infty$, is
\begin{equation}
A_t=-\frac{Q}{\lz}\big[J(\tfrac\pi2)-J(\phi)\big].
\label{At}
\end{equation}
Although $E$ obeys the T-dual law in $\Sigma$, the potential does not take the flat-space
T-dual form $Q/\sqrt{\Sigma^2+\lz^2}$, because $E$ is integrated along $x$ rather than along
$\Sigma$. The two agree at large distance only to leading order,
$-A_t\simeq Q/\Sigma-Q\lz^2/(3\Sigma^3)$ compared with $Q/\Sigma-Q\lz^2/(2\Sigma^3)$,
and at the throat $-A_t=J(\tfrac\pi2)\,Q/\lz\simeq0.955\,Q/\lz$.

The displacement flux $Q$ enters through one end and leaves through the other. Observers at
$x\to+\infty$ measure charge $+Q$, those at $x\to-\infty$ measure $-Q$, and by
Eq.~\eqref{massrule} both measure the same mass $M$. No charged matter is present anywhere.
Reflection exchanges the ends and reverses the sign of $\phi$ and of the
pulled-back electric two-form. The static solution is invariant under reflection
combined with scalar sign reversal and charge conjugation.

\section{Causal structure}\label{sec:causal}
Evaluating the metric function and its second derivative at the throat gives
\begin{equation}
A(0)=1-2I_0\frac{Q^2}{\lz^2},
\end{equation}
and 
\begin{equation}
A''(0)=\frac{4Q^2}{\lz^4}\Big(\frac{1}{2\sqrt2}-I_0\Big),
\end{equation}
with $I_0\simeq0.3017$ from Eq.~\eqref{I0}. For $Q\ne0$ the throat is the global minimum of $A$. Integrating the equation for $B$ expresses
$\dd A/\dd x$ for $x>0$ through $J(\arctan(x/\lz))$, whose derivative with respect to $x$ is positive and
decreasing, and this makes $\dd A/\dd x>0$. Since $A$ is even and tends to $1$ at both ends, the sign
of $A(0)$ alone fixes the number of horizons. The reconstructed geometries are classified as follows
[Fig.~\ref{fig}(a)].
\begin{itemize}
\item $|Q|<Q_*$: a smooth, horizonless, classically two-way traversable wormhole connecting two
 asymptotically flat ends of opposite charge.
\item $|Q|=Q_*=\lz/\sqrt{2I_0}\simeq1.287\,\lz$, with $M_*\simeq1.055\,\lz$: the throat becomes a
degenerate null surface, $A(0)=A'(0)=0$. Its near-horizon geometry is $\mathrm{AdS}_2\times S^2$
with sphere radius exactly $\lz$ and $\mathrm{AdS}_2$ radius $L_2=\sqrt{2/A''(0)}\simeq2.41\,\lz$.
This is a one-way wormhole.
\item $|Q|>Q_*$: two horizons at $\pm x_h$ enclose a T-region containing the throat. The geometry is
a regular black bounce permitting one-way passage through a black-hole region and a
white-hole region into a future exterior. For example,
$|Q|=1.6\lz$ gives $M\simeq1.63\lz$ and horizon area radius $\Sigma_h\simeq2.33\lz$.
\end{itemize}

The causal classes are those of Simpson and Visser~\cite{SV}, parametrized here by $|Q|/Q_*$
across the reconstructed actions, and the extremal configuration has $Q_*/M_*\simeq1.22$. In
Eddington--Finkelstein coordinates, $\dd v=\dd t+\dd x/A$, the metric is smooth through the zeros of
$A$, and all curvature invariants are finite.  For a general null vector $k^\mu$, Eq.~\eqref{einstein} gives
\begin{align*}
4\pi T_{\mu\nu}k^\mu k^\nu
  &= -(k^\mu\partial_\mu\phi)^2+ZE^2|k_\perp|^2,
\end{align*}
with 
\begin{align*}
|k_\perp|^2
  &=\Sigma^2\big[(k^\theta)^2+\sin^2\theta\,(k^\varphi)^2\big].
\end{align*}
In static regions the phantom gradient violates the null energy condition for radial and
sufficiently near-radial null directions. The purely tangential combination $\rho+p_t=ZE^2/(4\pi)$
is nonnegative. In the T-region, where $x$ is timelike, this combination is
$(A\lz^2+Q^2/Z)/(4\pi\Sigma^4)$ and becomes negative at the bounce for
$|Q|>2.0006\,\lz$.

 On the subcritical branch, consider a massless test scalar to quantify transmission
between the two ends.
With $\Phi=\Sigma^{-1}\psi(x)e^{-i\omega t}Y_{lm}$ and $\dd r_*=\dd x/A$ it obeys
$\dd^2\psi/\dd r_*^2+(\omega^2-V_l)\psi=0$, where
\begin{equation}
V_l=\frac{A\,l(l+1)}{\Sigma^2}+\frac{A\,(A\Sigma')'}{\Sigma},
\label{barrier}
\end{equation}
with throat value $V_l(0)=A(0)\,[\,l(l+1)+A(0)\,]/\lz^2$.

 For $|Q|=\lz$, the barrier peaks at the throat. Close to extremality,
$V_l(0)\to0$ while $V_l$ remains positive at fixed points away from the throat, so the maximum
moves away from $x=0$. For the benchmark $|Q|=\lz$, let $f_+$ be the solution of the radial equation
normalized to an outgoing wave of unit amplitude at the right end. Reflection symmetry and the
Wronskian give $\mathcal T_l=\omega^2/|f_+(0)\partial_{r_*}f_+(0)|^2$, where $r_*(0)=0$.
Numerical integration gives $\mathcal T_0\simeq2.87\times10^{-3}$ at $\omega\lz=0.1$,
$1.14\times10^{-5}$ at $\omega\lz=0.01$, and $0.944$ at $\omega\lz=0.5$.
For $l=1$, $\mathcal T_1\simeq4.23\times10^{-11}$ at $\omega\lz=0.1$.

The zero-frequency $s$-wave equation has the right-normalized solution
$f_+^{(0)}(x)=\Sigma(x)\int_x^\infty\dd y/[A(y)\Sigma(y)^2]$. At the throat
$f_+^{(0)}(0)=I$ and $\partial_{r_*} f_+^{(0)}(0)=-1/\lz$, with
\begin{equation*}
I=\lz\int_0^\infty\frac{\dd x}{A(x)\Sigma(x)^2}.
\end{equation*}
Thus $\mathcal T_0\sim(\omega\lz)^2/I^2$, with $I\simeq3.094$ for $|Q|=\lz$.
The test field therefore has power-law suppressed transmission at low frequency.

For $\lz\sim\ell_P$, quanta with $\omega\sim c/\lz$ have energy of order
$\hbar c/\lz$. Their associated gravitational radius $2G\hbar\omega/c^4$ is of order
$\lz$, so backreaction may be important. The flat-space T-dual Euclidean propagator
$\lz K_1(\lz p)/p$ is exponentially suppressed for $\lz p\gg1$~\cite{Padmanabhan,SSP,NSW}.
To infer Lorentzian transmission from this form factor would require a dynamical prescription
on the curved background. Equation~\eqref{barrier} describes a local test field, and the coupled
electromagnetic, dilaton and gravitational perturbations require their own analysis.
Whether quantum backreaction prevents communication through a Planck-size throat remains open.
For $\lz=\ell_P$, the elementary charge $|Q|=e=\sqrt{\alpha}\,\ell_P$ lies on the subcritical
branch, with $|Q|/Q_*\simeq0.066$.

\section{Schwinger effect and Wheeler wormholes}\label{sec:schwinger}

Classical topology-change theorems impose obstructions under specific
causality and energy assumptions~\cite{Geroch,Tipler}. The phantom scalar in
Eq.~\eqref{action} violates the null energy condition. Gravitational
pair-production instantons for specific Reissner--Nordstr\"om geometries
motivate asking whether the reconstructed solutions admit an analogous
process~\cite{GarfinkleStrominger,GGS}.

 Garfinkle and Strominger constructed an external-field instanton for
oppositely charged extremal Reissner--Nordstr\"om mouths identified at their
throats~\cite{GarfinkleStrominger}. In related Einstein--Maxwell--dilaton theories,
accelerating black-hole instantons recover the point-particle Schwinger exponent in
the weak-field limit~\cite{DGKT,DGGH}. These results motivate a channel in which the
external field separates oppositely charged mouths while the interior carries the flux.
In the present theory $\dd(Z\,{}^\star F)=0$. The flux through a sphere bounding a
smooth three-ball vanishes by Stokes' theorem. A handle can support nonzero flux
through its cross-section, with opposite fluxes through outward-oriented
spheres around the two mouths. A saddle for this channel must therefore supply the
topology that supports the Wheeler charge. The reconstructed potential is held
fixed throughout the process: at a chosen $|Q|$, both orientations of the flux
belong to the same action.

\begin{figure}[t]
\centering
\includegraphics[width=\columnwidth]{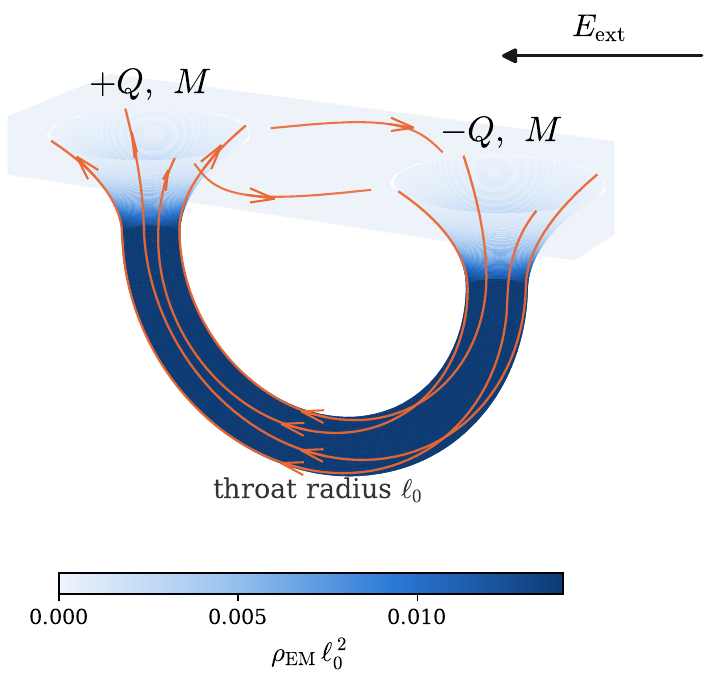}
\caption{Schematic Wheeler wormhole pair in an external field $E_{\rm ext}$ with
mouth charges $\pm Q$ and equal masses $M$, joined by a throat of radius $\lz$. The flux loops
through the throat and the exterior. Color indicates the electromagnetic energy density on the embedded
equatorial funnels for $|Q|=\lz$. The single-universe gluing and the separation
are illustrative.}
\label{figpair}
\end{figure}

Suppose each mouth admits an effective description as a particle of mass $M$
and charge magnitude $|Q|$  in a uniform electric field of magnitude $E_{\rm ext}$.
The Schwinger worldline saddle then has radius
$M/(|Q|E_{\rm ext})$ and, after Lorentzian continuation, gives the initial
separation~\cite{Schwinger,AffleckManton}
\begin{equation}
d=\frac{2M}{|Q|E_{\rm ext}} .
\label{sep}
\end{equation}
Figure~\ref{figpair} illustrates the proposed single-universe configuration.\\
\\

In this description the number of pairs nucleated per unit volume and unit time takes the
Schwinger form
\begin{equation}
\Gamma\;\propto\;e^{-\mathcal W_{\rm Sch}},\qquad
\mathcal W_{\rm Sch}=\frac{\pi M^{2}}{\hbar\,|Q|\,E_{\rm ext}} ,
\label{gamma}
\end{equation}
 Here $\mathcal W_{\rm Sch}$ is the dimensionless Schwinger worldline exponent,
with $\hbar=\ell_P^2$ in units $G=c=1$. For an electron--positron pair, $M=m_e$ and $Q=e$, Eq.~\eqref{gamma} is Schwinger's
exponent $\pi m_e^2c^3/(\hbar eE)$~\cite{Schwinger}.

 For a circular worldline of radius $R$, the Euclidean action is
$S_E(R)=2\pi MR-\pi |Q|E_{\rm ext}R^2$~\cite{AffleckManton}. At its stationary point
$R=M/(|Q|E_{\rm ext})$, one obtains $\mathcal W_{\rm Sch}=S_E(R)/\hbar$ and $d=2R$.
The exponential is small for $\mathcal W_{\rm Sch}\gg1$, where the leading saddle approximation is
controlled. At $\mathcal W_{\rm Sch}\sim1$, the benchmark only locates the scale at which the
exponential ceases to be small. The fluctuation prefactor for the proposed mouths
and corrections to the single-worldline saddle are undetermined.

For an ordinary particle $M$ and $Q$ are independent. For a Wheeler wormhole the mass rule fixes
$M=\kappa Q^2/\lz$, with $\kappa=\sqrt2\,\mathbf E(\tfrac12)/3\simeq0.637$, so that
\begin{equation}
\mathcal W_{\rm Sch}=\frac{\pi\kappa^2|Q|^3}{\hbar\,\lz^2E_{\rm ext}} .
\label{rate}
\end{equation}
 At fixed $\lz$ and $E_{\rm ext}$, the point-particle exponent scales as $|Q|^3$
across the reconstructed actions. For $\lz=\ell_P$, this gives
$\mathcal W_{\rm Sch}(Q_*)/\mathcal W_{\rm Sch}(e)\simeq3.42\times10^3$. At $|Q|=e$, the external field
is $0.026/\mathcal W_{\rm Sch}$ times the throat field. Together with $d/\lz\gg1$ at the benchmark below,
this checks the local field-strength and length-scale assumptions of the probe estimate.
A gravitational production rate or horizon-entropy factor would require a saddle in a
specified fixed theory, including matching to the external field, scalar boundary conditions,
and a prescription for the Euclidean phantom sector.

For the benchmark $|Q|=e$ and $\lz=\ell_P$, the mouth mass is
 $Mc^2=\kappa\alpha m_Pc^2\simeq5.67\times10^{16}\,\mathrm{GeV}$. The point
$\mathcal W_{\rm Sch}=1$ corresponds to $E_{\rm ext}\simeq5.12\times10^{58}\,\mathrm{V/m}$
and $d\simeq137\,\ell_P$. In SI units, with the convention
$E_P=c^2/(\sqrt{4\pi\epsilon_0G}\,\ell_P)$, the field is
$7.94\times10^{-4} E_P$. The separation is large on the throat scale
at this benchmark, while the exponent is of order unity.

 The extremal member $|Q|=Q_*$ provides a natural candidate for matching
to the throat of an accelerating pair. On either exterior side,
$A(x)\simeq x^2/L_2^2$. Setting $t=-i\tau$ gives
\begin{equation}
\dd s_E^2\simeq
  \frac{x^2}{L_2^2}\dd\tau^2+
  \frac{L_2^2}{x^2}\dd x^2+\lz^2\dd\Omega^2 .
\label{eq:euclidean_throat}
\end{equation}
The proper radial distance to $x=0$ diverges logarithmically. The Euclidean time
circle shrinks only at this infinite-distance end, so the extremal end imposes
no conical regularity period. The limiting sphere has area $4\pi\lz^2$ and
carries finite displacement flux. In a single-period Euclidean ansatz with
simple mouth and acceleration horizons, their surface gravities, computed with
the same Killing normalization, must agree for both to be smooth. These
local regularity conditions also occur in accelerating charged-black-hole
instantons~\cite{DGKT,DGGH}.

For a weak external field, define $\epsilon=E_{\rm ext}\lz$, where $E_{\rm ext}$
is the field magnitude. At extremality the worldline estimate becomes
\begin{equation}
\begin{split}
\frac{R_*}{\lz} &\simeq\frac{0.820}{\epsilon},
\end{split}
\label{eq:extremal_schwinger}
\end{equation}
and 
\begin{equation}
\begin{split}
\mathcal W_{\rm Sch,*}
 &\simeq\frac{2.72}{\epsilon}\frac{\lz^2}{\ell_P^2}.
\end{split}
\label{eq:extremal_schwinger}
\end{equation}
For example, $\epsilon=10^{-2}$ gives $R_*\simeq82\,\lz$ and a worldline exponent
of about $272$ when $\lz=\ell_P$. The scale separation allows an overlap region
$\lz\ll r\ll R_*$, with $r$ the distance from a mouth, for matching a nearly
isolated exterior to an accelerating far region. The large exponent allows
a saddle expansion of the worldline contribution. A semiclassical treatment
of the throat geometry also requires curvatures small in Planck units, a
condition available when $\lz\gg\ell_P$.

The reconstructed $V$ and $Z$ satisfy $V=V_{,\phi}=Z_{,\phi}=0$ and $Z=1$ at
$\phi=\pm\pi/2$, using their limits from the static solution. An electric Melvin
electrovacuum with constant scalar at either value is therefore an admissible
Lorentzian reference background. The isolated wormhole has opposite scalar
limits at its two ends. A single-universe saddle would have to match the mouth
fields to common exterior scalar boundary data and include any scalar
interpolation in the solution. The gravitational tunneling exponent would be
\begin{equation}
\mathcal W_{\rm grav}
 =\frac{\operatorname{Re}(I_E^{\rm pair}-I_E^{\rm ref})}{\hbar},
\label{eq:grav_schwinger}
\end{equation}
with the two Euclidean actions evaluated at matching boundary data. The calculation
also requires a continuation or contour for the electric and phantom sectors
and a fluctuation analysis appropriate to a tunneling saddle.
Equations~\eqref{rate} and \eqref{eq:extremal_schwinger} give a weak-field target
for the leading exponent if the saddle admits the point-particle limit.
Construction and evaluation of the saddle remain open.

For the ER\,=\,EPR interpretation considered here, the Lorentzian continuation
must prepare an entangled state and the bridge must admit no causal signal
in either direction between the two exterior regions associated with the pair.
The horizonless branch, including the elementary-charge benchmark, permits
two-way transmission. A one-way causal route would also fail this criterion
if it reached the other member's exterior. The extremal Euclidean end supplies
a candidate for the matching problem. The relevant test is the global causal
structure of the pair geometry, since the one-way extension of the isolated
solution leaves open which exteriors are sampled by a pair-creation saddle.
Holographic Schwinger examples illustrate the relation through a
nontraversable bridge on a string worldsheet and a specified entangled
state~\cite{JensenKarch,Sonner,MaldacenaSusskind}.

\section{Conclusions}

In this paper we have constructed exact, smooth, reflection-symmetric
charged wormholes and black bounces in four-dimensional Einstein gravity
coupled to a phantom dilaton with a nonminimal Maxwell coupling
$Z(\phi)=(1+\cos^2\phi)^{3/2}$. The minimum areal radius of every
solution is the zero-point length $\ell_0$, and the electric field
obeys the T-duality-inspired Coulomb law exactly in the areal radius.
Unlike earlier T-duality-inspired geometries built on effective sources,
the construction follows from a local covariant action. The displacement
satisfies an ordinary Gauss law, the total stress-energy tensor is
conserved, and the energy that the T-dual field would exchange with an
effective current in flat space is carried by the dilaton. Einstein's
equations reduce to a single linear equation for the lapse, which we
solved in closed form in terms of incomplete elliptic integrals.

The solutions realize both halves of Wheeler's program. Electric flux
enters one mouth and leaves the other, so observers at the two
asymptotically flat ends measure charges $+Q$ and $-Q$, although no
charged matter is present anywhere. Reflection symmetry removes the odd
homogeneous solution of Eq.~\eqref{ode} that would otherwise carry a free mass
parameter, and asymptotic flatness then fixes the same ADM mass at both
ends,
$M=\sqrt{2}\,\mathbf{E}(\tfrac12)\,Q^2/(3\ell_0)\simeq 0.637\,Q^2/\ell_0$.
In the Komar integral the electromagnetic field contributes $3M/2$ and
the scalar potential $-M/2$, while the phantom kinetic term drops out
and only supplies the radial violation of the null energy condition.
These statements hold within the reconstructed family. The scalar
potential scales as $V=(Q^2/\ell_0^4)\,v(\phi)$, so different values of
$|Q|$ correspond to different actions at fixed $\ell_0$.

The single ratio $|Q|/\ell_0$ sets the causal structure. For
$|Q|<Q_*=\ell_0/\sqrt{2I_0}\simeq 1.287\,\ell_0$ the geometry is a
horizonless, two-way traversable wormhole. At $|Q|=Q_*$ the throat
becomes a degenerate null surface with near-horizon geometry
$\mathrm{AdS}_2\times S^2$, with radii $L_2\simeq 2.41\,\ell_0$ and
$\ell_0$. For $|Q|>Q_*$ two horizons enclose the throat and the
solution is a regular black bounce. On the traversable branch, the
transmission of a test scalar is suppressed as $\omega^2$ at low
frequency and becomes of order unity for $\omega\ell_0\sim 0.5$. For a
Planck-size throat the elementary charge lies well inside this branch,
with $|Q|/Q_*\simeq 0.066$. There, however, the quanta that cross
efficiently have gravitational radii comparable to $\ell_0$, so
whether signals actually propagate depends on quantum backreaction,
which we have not addressed.

We have also proposed that such wormholes could be nucleated in pairs
by an external electric field. Treating each mouth as a point particle
of mass $M$ and charge $|Q|$, the mass rule turns the Schwinger exponent
into $\mathcal{W}_{\rm Sch}=\pi\kappa^2|Q|^3/(\hbar\,\ell_0^2 E_{\rm ext})$,
which scales as $|Q|^3$ across the family. The extremal member is a
natural candidate for the throat of the corresponding instanton. Its
Euclidean throat lies at infinite proper distance and imposes no
conical regularity condition. In the weak-field regime it gives the
estimates $R_*\simeq 0.82\,\ell_0/\epsilon$ and
$\mathcal{W}_{\rm Sch,*}\simeq 2.72\,\ell_0^2/(\epsilon\,\ell_P^2)$,
with a parametrically wide overlap region for matching to an
accelerating exterior. This is a point-particle estimate, not a
gravitational instanton. It provides a target that a genuine saddle in
a fixed action should reproduce.

Several questions remain open. The neutral Ellis--Bronnikov endpoint is
radially unstable~\cite{EllisInstability}, so the stability of the charged geometries requires
a full analysis of coupled gravitational, dilaton and electromagnetic
perturbations. The pair-creation saddle itself still has to be
constructed. That requires a prescription for the Euclidean phantom
sector, matching to common exterior scalar boundary data, and an
evaluation of the action and its fluctuation determinant. Finally, an
ER\,=\,EPR interpretation requires a nontraversable bridge between the
exteriors of an entangled pair. The horizonless branch, including the
elementary-charge benchmark, does not meet this criterion. The extremal
and supercritical members are the relevant candidates, and the decisive
test is the global causal structure of the pair geometry. More broadly,
the link to string theory used here is an analogy rather than a
derivation. Embedding the phantom dilaton and the coupling $Z(\phi)$ in
a controlled string compactification would put the construction on
firmer ground.

\end{document}